\documentclass{article}
\usepackage{fullpage}
\usepackage{graphicx} 
\usepackage{amsmath,amsthm,amssymb,mathtools}
\usepackage[colorlinks,citecolor=blue,bookmarks=true,linktocpage]{hyperref}
\usepackage[capitalize]{cleveref}
\usepackage{xcolor}
\usepackage{enumitem}
\setlist[itemize]{itemsep=3pt,parsep=0pt,topsep=2pt}
\usepackage[backend=biber,url=false,arxiv=abs,maxbibnames=100,isbn=false,sortcites=true]{biblatex}
\usepackage{todonotes}
\usepackage{tcolorbox}

\usepackage{algorithm}
\usepackage{algpseudocode}

\usepackage{complexity}

\usepackage{lineno}
\newcommand*\patchAmsMathEnvironmentForLineno[1]{
  \expandafter\let\csname old#1\expandafter\endcsname\csname #1\endcsname
  \expandafter\let\csname oldend#1\expandafter\endcsname\csname end#1\endcsname
  \renewenvironment{#1}
     {\linenomath\csname old#1\endcsname}
     {\csname oldend#1\endcsname\endlinenomath}}
\newcommand*\patchBothAmsMathEnvironmentsForLineno[1]{
  \patchAmsMathEnvironmentForLineno{#1}
  \patchAmsMathEnvironmentForLineno{#1*}}
\AtBeginDocument{
\patchBothAmsMathEnvironmentsForLineno{equation}
\patchBothAmsMathEnvironmentsForLineno{align}
\patchBothAmsMathEnvironmentsForLineno{flalign}
\patchBothAmsMathEnvironmentsForLineno{alignat}
\patchBothAmsMathEnvironmentsForLineno{gather}
\patchBothAmsMathEnvironmentsForLineno{multline}
}

\newcommand{\cn}{N^{\cap}}
\newcommand{\bigOh}{\mathcal{O}}

\theoremstyle{definition}

\newtheorem{theorem}{Theorem}
\newtheorem{lemma}{Lemma}

\newtheorem{corollary}{Corollary}

\newtheorem{claim}{Claim}
\newenvironment{claimproof}[1]{\par\noindent\textit{Proof of Claim}.\space#1}{\hfill $\blacksquare$}

\title{On the output-sensitive complexity of Bron--Kerbosch algorithms\thanks{This work is partially supported by JSPS Kakenhi Grant Numbers
JP23K28034, 
JP24H00686, 
JP24H00697, 
JP25K00136, 
JP25K03080, 
JP25K21273, 
JP26K02980. 
}
}
\author{Yasuaki Kobayashi \and Kazuhiro Kurita}
\date{}

\begin{document}

\maketitle

\begin{abstract}
    The Bron--Kerbosch algorithm with pivoting (Bron and Kerbosch, Commun.~ACM 1973) is one of the most widely used algorithms for enumerating maximal cliques.
    Although its worst-case running time is known to be optimal (with respect to the number of vertices) and its practical performance is remarkably good, its output-sensitive complexity has remained open.
    In this paper, we show that the Bron--Kerbosch algorithm with the standard pivoting rule does not run in output-polynomial time.
    More precisely, we construct an infinite family of $n$-vertex graphs with $O(n^{3/2})$ maximal cliques on which the algorithm makes $2^{\Omega(\sqrt{n})}$ recursive calls.
    We also extend our construction to the degeneracy-based variant of Eppstein, L\"offler, and Strash (Eppstein, L\"offler, and Strash, ACM J.~Exp.~Algorithmics 2013).
\end{abstract}

\section{Introduction}

Enumerating maximal cliques in a graph is a fundamental and extensively studied problem in graph algorithms and data mining.
Since maximal cliques can be seen as inclusion-wise maximal sets of mutually related objects, their enumeration arises in a variety of applications, including community detection in social networks~\cite{PallaDFV05} and the identification of protein complexes in biological networks~\cite{ZhangPKS08}. 
As shown by Moon and Moser~\cite{MoonM65}, every $n$-vertex graph has $\bigOh(3^{n/3})$ maximal cliques, and this bound is asymptotically tight. 
Thus, any algorithm for enumerating all maximal cliques necessarily requires exponential time in the worst case. Nevertheless, the number of maximal cliques can be substantially smaller in practice, motivating the development of algorithms whose running time depends not only on the input size but also on the number of maximal cliques.

From the perspective of enumeration complexity, the problem of enumerating all maximal cliques can be solved in \emph{polynomial delay}; that is, all maximal cliques can be generated without duplication such that the running time between every two consecutive solutions, the preprocessing time, and the postprocessing time are all polynomially bounded in the input size.
The first polynomial-delay algorithm was given by Tsukiyama, Ide, Ariyoshi, and Shirakawa~\cite{TsukiyamaIAS77}. 
Subsequently, Chiba and Nishizeki~\cite{ChibaN85} developed an algorithm with amortized delay $\bigOh(\alpha m)$, where $\alpha$ and $m$ denote the arboricity and the number of edges of the input graph, respectively. 
Makino and Uno~\cite{MakinoU04} obtained a faster algorithm for dense graphs with a delay of $\bigOh(n^\omega)$, where $\omega$ is the exponent of square matrix multiplication. 
This bound was further improved to $\bigOh(n^{2.093362})$ by Comin and Rizzi~\cite{CominR18} using rectangular matrix multiplication (with preprocessing time $\bigOh(n^{\omega + 3})$). 
Despite these theoretical advances, one of the most widely used algorithms for enumerating maximal cliques in practice is the classical backtracking algorithm due to Bron and Kerbosch~\cite{BronK73}, which predates all of the aforementioned polynomial-delay algorithms.

Bron and Kerbosch~\cite{BronK73} developed two backtracking algorithms for enumerating all maximal cliques of a given graph $G$.
A modern formulation of the second algorithm, which employs a pivoting rule, is given in \cref{alg:bron-kerbosch}. 
The sets $R$, $P$, and $X$ of vertices in the recursive procedure represent the set of vertices already included in the clique, the set of candidate vertices for extending the clique, and the set of vertices excluded from the clique, respectively. 
Hence, the set $R$ always forms a (not necessarily maximal) clique in $G$, and it holds that $P \cup X = \cn_G(R)$, where $\cn_G(R) = \bigcap_{v \in R}N_G(v)$ with $\cn_G(\emptyset) = V(G)$.
Calling \textsc{BronKerbosch}$(\emptyset, V(G), \emptyset)$, we can enumerate all the maximal cliques in $G$~\cite{BronK73}.
The algorithm has been shown to perform well on real-world instances~\cite{ConteT22,EppsteinLS13,TomitaTT06} and is implemented in widely used graph libraries such as NetworkX\footnote{\url{https://networkx.org/documentation/stable/reference/algorithms/generated/networkx.algorithms.clique.find_cliques.html}.}.
The key to its efficiency is the pivoting rule, which chooses a pivot $u \in P \cup X$ maximizing $|P \cap N_G(u)|$ and restricts the branching to the vertices in $P \setminus N_G(u)$, which drastically improves the practical performance of the algorithm~\cite{BronK73}.
Tomita, Tanaka, and Takahashi~\cite{TomitaTT06} later presented an algorithm called \textsc{CLIQUES}, which essentially employs the same pivoting rule but outputs maximal cliques in a tree-like manner. 
They proved that \textsc{CLIQUES} runs in $\bigOh(3^{n/3})$ time, which is worst-case optimal with respect to the number of vertices~$n$ since Moon--Moser graphs have $\Omega(3^{n/3})$ maximal cliques~\cite{MoonM65}. 
The relationship between the two algorithms was subsequently discussed by Cazals and Karande~\cite{CazalsK08}.
Thus, the pivoting rule used in \cref{alg:bron-kerbosch} is now regarded as a standard pruning rule in the Bron--Kerbosch algorithm, and we refer to their algorithm as the Bron--Kerbosch algorithm with \emph{the standard pivoting rule}.

\begin{algorithm}
\caption{Bron--Kerbosch algorithm with the standard pivoting rule}
\label{alg:bron-kerbosch}
\begin{algorithmic}[1]
\Require A graph $G$ and pairwise disjoint sets
         $R,P,X\subseteq V(G)$ such that $R$ is a clique and $P \cup X = \cn_G(R)$.
\Ensure Outputs every maximal clique $K$ satisfying
        $R\subseteq K\subseteq R\cup P$ and $K\cap X=\emptyset$.

\Procedure{BronKerbosch}{$R,P,X$}
    \If{$P=\emptyset$ and $X=\emptyset$}
        \State \textbf{output} $R$
        \State \Return
    \EndIf

    \State Choose a pivot $u \in P \cup X$ maximizing $|P \cap N_G(u)|$
    \State $P' \gets P$
    \State $X' \gets X$
    \ForAll{$v \in P \setminus N_G(u)$}
        \State \Call{BronKerbosch}{$
            R\cup\{v\},\,
            P'\cap N_G(v),\,
            X'\cap N_G(v)
        $}
        \State $P' \gets P' \setminus \{v\}$
        \State $X' \gets X' \cup \{v\}$
    \EndFor
\EndProcedure
\end{algorithmic}
\end{algorithm}

While the Bron--Kerbosch algorithm with the standard pivoting rule~\cite{BronK73,TomitaTT06} is theoretically optimal with respect to the input size and performs very well on real-world instances, the \emph{output-sensitive complexity} of this algorithm has not been well understood, where the output-sensitive complexity measures the running time of algorithms in the combined size of the input size~$n$ (i.e., the number of vertices) and the output size~$N$ (i.e., the number of maximal cliques).
Cazals and Karande mentioned that the output-sensitive complexity of the algorithm was left open~\cite{CazalsK08}.
Conte and Tomita~\cite{ConteT22} partially answered this question by showing that the delay of this algorithm can be exponential in the input size.
This does not mean that the running time of the Bron--Kerbosch algorithm with the standard pivoting rule requires super-polynomial time with respect to the output size~$N$.
They also mentioned the output-sensitive complexity of this algorithm as an open question.
In this paper, we provide a negative answer to this question.

\begin{theorem}\label{thm:main}
    For infinitely many $n$, there is an $n$-vertex graph that has $\bigOh(n^{3/2})$ maximal cliques, and the Bron--Kerbosch algorithm with the standard pivoting rule requires $2^{\Omega(\sqrt{n})}$ recursive calls; that is, the Bron--Kerbosch algorithm does not run in output-polynomial time.
\end{theorem}

It is worth noting that, in our construction, an exponential number of recursive calls is unavoidable, no matter how ties are broken in pivot selection.
Hence, to design an output-polynomial time algorithm, we need a different pivoting rule.
Eppstein, L\"offler, and Strash \cite{EppsteinLS13} gave an algorithm for enumerating all maximal cliques with running time $\bigOh(3^{d/3}dn)$ when the degeneracy of the input graph is at most $d$, that is, the problem of enumerating all maximal cliques is fixed-parameter tractable when parameterized by the degeneracy $d$.
We can modify the family of graphs used in \cref{thm:main} to construct adversarial instances for this algorithm.

\paragraph*{AI usage.}
The authors used OpenAI's GPT-6 (Astra) to assist in developing the results and simplifying and refining the proofs. 
The authors have verified the correctness of all results in this paper and take full responsibility for them.

\section{Proof of \cref{thm:main}}
For a nonnegative integer $k$, we write $[k] = \{1, \dots, k\}$.

\begin{figure}
    \centering
    \includegraphics[width=0.4\linewidth]{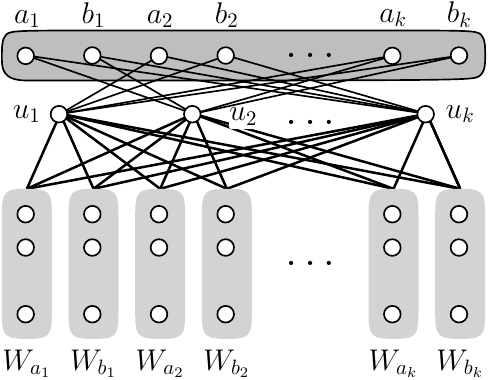}
    \caption{The figure depicts the graph $G_k$. For clarity, edges inside $C$ and edges between $C$ and $W$ are not drawn in this figure.}
    \label{fig:g_k}
\end{figure}

Let $k \ge 2$.
We construct a graph $G_k$ as follows.
The graph $G_k$ contains a clique $C = \{a_i, b_i : i \in [k]\}$ and two independent sets $U = \{u_i : i \in [k]\}$ and $W$.
The vertex set $W$ consists of $W_q$ for $q \in C$, where $W_q$ contains $k + 3$ vertices.
$G_k[U \cup W]$ induces a biclique, that is, $U$ is completely joined to $W$.
Each $u_i \in U$ is adjacent to all vertices in $C \setminus \{a_i, b_i\}$, and each $w \in W_q$ is adjacent to all vertices in $C \setminus \{q\}$ for $q \in C$.
The graph $G_k$ contains $n_k \coloneqq |C| + |U| + |W| = 2k + k + 2k(k+3) = 2k^2 + 9k$ vertices and is illustrated in \cref{fig:g_k}.
Throughout this section, we fix $k$ and write $G = G_k$.

\begin{lemma}\label{lem:nclique}
    The number of maximal cliques in $G$ is at most $2k^3 + 8k^2 + 6k + 1$.
\end{lemma}
\begin{proof}
    Since $C$ is a clique, every maximal clique $K$ of $G$ is uniquely determined by $K \setminus C$.
    Moreover, as both $U$ and $W$ are independent sets, $K$ contains at most one vertex from each of $U$ and $W$.

    If $K \cap W = \emptyset$, then $K = C$, as otherwise any clique containing $u_i$ can be extended by a vertex of $W_{a_i}$.
    
    For each $w \in W$, there are at most $k + 1$ maximal cliques $K$ with $K \cap W = \{w\}$: there are at most $k$ possible choices for $K$ with $K \cap U = \{u_i\}$ for some $u_i \in U$ and at most one choice for $K$ with $K \cap U = \emptyset$.
    Thus, the number of maximal cliques in $G$ is at most
    \[
    1 + (k + 1)|W| = 1 + 2k(k + 1)(k + 3) = 2k^3 + 8k^2 + 6k + 1.  
    \qedhere
    \]
\end{proof}

Now, we analyze \cref{alg:bron-kerbosch} on $G$.
The algorithm is initially called as \textsc{BronKerbosch}$(\emptyset, V(G), \emptyset)$ and generates recursive calls of the form $(R, P, X)$.
The running time of the algorithm is indeed at least the number of recursive calls generated from the initial call $(\emptyset, V(G), \emptyset)$.
We say that a recursive call $(R, P, X)$ \emph{directly generates} a recursive call $(R', P', X')$ if $(R, P, X)$ calls \textsc{BronKerbosch}$(R', P', X')$.

The key idea behind the lower bound is as follows: At each recursive call $(R, P, X)$ satisfying a certain invariant, the pivot is chosen from $U$, say $u_i$, and then the algorithm directly generates two recursive calls $(R_1, P_1, X_1)$ and $(R_2, P_2, X_2)$ with $R_1 = R \cup \{a_i\}$ and $R_2 = R \cup \{b_i\}$ that also satisfy the invariant.
Hence, the number of recursive calls generated from the initial call $(\emptyset, V(G), \emptyset)$ is at least $2^k$, which proves \Cref{thm:main} by setting $n = 2k^2 + 9k$.

For $q \in C$, let $\bar q$ denote the other vertex in the pair containing $q$ : $\bar a_i = b_i$ and $\bar b_i = a_i$.
For $R \subseteq C$, let $\bar R = \{\bar q : q \in R\}$.
For an integer $r \in [k] \cup \{0\}$, a recursive call $(R, P, X)$ is said to be \emph{$r$-good} if $|R| = r$, $R \subseteq C$, and $X \subseteq U \cup \bar R$.
Note that $(\emptyset, V(G), \emptyset)$ is $0$-good.

Our goal is to show a lower bound on the number of $k$-good recursive calls made by the initial call $(\emptyset, V(G), \emptyset)$.
Note that some recursive calls directly generated from an $r$-good recursive call for some $r < k$ are not necessarily $(r + 1)$-good, while our proof only ensures that there are at least two recursive calls that are $(r + 1)$-good, which is sufficient to prove the lower bound of $2^k$.

\begin{lemma}\label{lem:invariant}
    Let $(R, P, X)$ be a recursive call that is $r$-good for some $r < k$.
    Then, every pivot $u$ maximizing $|P \cap N_G(u)|$ belongs to $U$.
\end{lemma}
\begin{proof}
    Suppose that $(R, P, X)$ is $r$-good.
    Then, $|R| = r < k$, $R \subseteq C$, and $X \subseteq U \cup \bar R$.
    Since $P \cup X = \cn_G(R)$, $u_i \in P \cup X$ if and only if $R \cap \{a_i, b_i\} = \emptyset$.
    As $|R| < k$, we have $U \cap \cn_G(R) \neq \emptyset$.
    For $u \in U \cap \cn_G(R)$, there are at most $k + 2$ non-neighbors (including itself), and hence $|P \setminus N_G(u)| \le k + 2$.
    Let $q \in C \setminus R$.
    Then, since $W_q \subseteq \cn_G(C \setminus \{q\}) \subseteq \cn_G(R)$, $P \cup X = \cn_G(R)$, and $X \cap W_q = \emptyset$, we have $W_q \subseteq P$.
    As $W$ is an independent set, $W_q \subseteq P \setminus N_G(v)$ for $v \in W \cap \cn_G(R)$.
    Moreover, for $v \in C \cap \cn_G(R)$, it follows that $v \in C \setminus R$, and then $W_v \subseteq P \setminus N_G(v)$.
    Hence, $P \setminus N_G(v)$ contains at least $k + 3$ vertices.
    This implies that
    \begin{align*}
        |P \setminus N_G(u)| \le k + 2 < k + 3 \le |P \setminus N_G(v)|,
    \end{align*}
    and hence $|P \cap N_G(u)| > |P \cap N_G(v)|$ for $u \in U \cap \cn_G(R)$ and $v \in (C \cup W) \cap \cn_G(R)$.
    Therefore, the pivot is chosen from $U \cap (P \cup X)$.
\end{proof}

\begin{lemma}\label{lem:two-children}
    Let $(R, P, X)$ be a recursive call that is $r$-good for some $r < k$.
    Then, there are at least two $(r+1)$-good recursive calls directly generated from $(R, P, X)$.
\end{lemma}
\begin{proof}
    By~\Cref{lem:invariant}, the chosen pivot is some $u_i \in U$.
    Since $u_i \in P \cup X$, we have $R \cap \{a_i, b_i\} = \emptyset$. 
    As $C$ is a clique and $X \subseteq U \cup \overline{R} $, both $a_i$ and $b_i$ belong to $P$. 
    Therefore,
    \begin{align*}
        P \setminus N_G(u_i) = \{a_i, b_i\} \cup (P \cap U).    
    \end{align*}
    Thus, two recursive calls $(R \cup \{a_i\},P_1,X_1)$ and $(R \cup \{b_i\},P_2,X_2)$ are directly generated from $(R,P,X)$.
    As $|R \cup \{a_i\}| = |R \cup \{b_i\}| = r + 1$, $R \cup \{a_i\} \subseteq C$, and $R \cup \{b_i\} \subseteq C$, to prove the claim, it suffices to show that $X_1 \subseteq U \cup \bar{R} \cup \{b_i\}$ and $X_2 \subseteq U \cup \bar{R} \cup \{a_i\}$.

    Let $v \in X_1 \setminus X$.
    Then, we have $v \in P \setminus N_G(u_i) = \{a_i, b_i\} \cup (P \cap U)$.
    As either $v = b_i$ or $v \in P \cap U$, it holds that $v \in U \cup \bar R \cup \{b_i\}$, and hence $X_1 \subseteq U \cup \bar{R} \cup \{b_i\}$.
    The latter claim follows by symmetry.
\end{proof}

The lemma ensures that there are at least $2^k = 2^{\Omega(\sqrt{n_k})}$ recursive calls that are $k$-good generated from the initial call $(\emptyset, V(G_k), \emptyset)$.
By~\cref{lem:nclique}, $G_k$ has $\bigOh(n_k^{3/2})$ maximal cliques.
This completes the proof of \cref{thm:main}.

We can construct adversarial instances for the algorithm of Eppstein, L\"offler, and Strash~\cite{EppsteinLS13} by modifying the construction used in \cref{thm:main}.
The algorithm of \cite{EppsteinLS13} first computes a degeneracy ordering $v_1, \dots, v_n$ of $G$ and invokes \cref{alg:bron-kerbosch} with appropriate parameters.
An ordering $v_1, \dots, v_n$ of vertices of $G$ is called a \emph{$d$-degenerate ordering} if $|N_G(v_i) \cap \{v_{i+1}, \dots, v_{n}\}| \le d$ for each $1 \le i \le n$.
The \emph{degeneracy} of $G$ is the smallest $d$ such that $G$ admits a $d$-degenerate ordering, and its ordering is called a \emph{degeneracy ordering} of $G$.
The algorithm is given in \cref{alg:degeneracy}.
It is well known that the graph has degeneracy at most $d$ if and only if every nonempty induced subgraph has a vertex of degree at most $d$~\cite{LickW70}.

\begin{algorithm}
\caption{Bron--Kerbosch algorithm with degeneracy ordering}
\label{alg:degeneracy}
\begin{algorithmic}[1]
\Procedure{BronKerboschDegeneracy}{$G$}
    \State Compute a degeneracy ordering $v_1, \dots v_n$ of $G$
    \For{$i = 1, \dots, n$}
        \State $P \leftarrow N_G(v_i) \cap \{v_{i+1}, \dots, v_n\}$
        \State $X \leftarrow N_G(v_i) \cap \{v_1, \dots, v_{i-1}\}$
        \State \textsc{BronKerbosch}($\{v_i\}, P, X$)
    \EndFor
\EndProcedure
\end{algorithmic}
\end{algorithm}

\begin{corollary}\label{cor:main}
    For infinitely many $n$, there is an $n$-vertex graph that has $\bigOh(n^{3/2})$ maximal cliques, and \cref{alg:degeneracy} requires $2^{\Omega(\sqrt{n})}$ recursive calls.
\end{corollary}
\begin{proof}
    To the graph $G_k$ constructed in the proof of \cref{thm:main}, we add a vertex $z$ and a clique $Q$ of $n_k = 2k^2 + 9k$ vertices.
    Then, we add an edge between each vertex in $Q \cup \{z\}$ and each original vertex in $C \cup U \cup W$.
    Let $H_k$ denote the graph obtained in this way.

    We first observe that the number of maximal cliques in $H_k$ is exactly twice that of $G_k$.
    This follows from the fact that each maximal clique in $H_k$ is of the form $K \cup \{z\}$ or $K \cup Q$ for some maximal clique $K$ in $G_k$.
    We now claim that, in any degeneracy ordering, $z$ is the first vertex. 
    Assuming this claim, \cref{alg:degeneracy} invokes \textsc{BronKerbosch}($\{z\}, V(G_k), \emptyset$), which generates at least $2^k$ recursive calls, as shown in \cref{thm:main}.

    \begin{claim}\label{claim:degeneracy}
        The degeneracy of $H_k$ is $n_k + 3k - 1$.
    \end{claim}
    \begin{claimproof}
        Let $H = H_k$.
        Observe that
        \begin{align*}
            |N_H(z)| &= |C \cup U \cup W| = n_k\\
            |N_H(w) \setminus \{z\}| &= |(C \setminus \{q\}) \cup U \cup Q| = n_k + 3k - 1 \quad (\text{for each } w \in W_q)\\
            |N_H(u_i) \setminus (W \cup \{z\})| &= |(C \setminus \{a_i, b_i\}) \cup Q| = n_k + 2k - 2 \quad (\text{for each } u_i \in U)\\ 
            |N_H(q) \setminus (W \cup U \cup \{z\})| &= |(C \setminus \{q\}) \cup Q| = n_k + 2k - 1 \quad (\text{for each } q \in C).
        \end{align*}
        Thus, any ordering of the form $z, W, U, C, Q$ (in any order within each set) yields an $(n_k + 3k - 1)$-degenerate ordering of $H_k$.
        On the other hand, each vertex in $H_k - z$ has at least $n_k +3k - 1$ neighbors, and thus the degeneracy of $H_k$ is at least $n_k + 3k - 1$.
    \end{claimproof}

    Consider an arbitrary degeneracy ordering of $H_k$.
    By~\cref{claim:degeneracy}, the first vertex of this ordering has degree at most $n_k + 3k - 1$ in $H$.
    As each $w \in W$ has $|N_H(w)| = n_k + 3k$ neighbors, $w$ is not the first vertex in this ordering.
    Similarly, since $|N_H(u_i)| = n_k + 2k-2 + 2k(k+3) + 1 = n_k+2k^2+8k-1 \ge n_k + 3k$ for each $u_i \in U$, $|N_H(q)| = n_k + 2k - 1 + (2k-1)(k+3) + k - 1 + 1 = n_k + 2k^2 + 8k - 4 \ge n_k + 3k$ for each $q \in C$, and $|N_H(p)| = n_k + n_k - 1 \ge n_k + 3k$ for each $p \in Q$, the first vertex of this ordering is $z$.

    Since $H_i$ has $\Theta(k^2)$ vertices and $\bigOh(k^3)$ maximal cliques, the corollary holds.
\end{proof}



\printbibliography
\end{document}